\documentclass[floatfix, twocolumn, 10pt, aps, prd, amsmath, amssymb, superscriptaddress]{revtex4-2}
\usepackage{graphicx}
\usepackage{hyperref}
\usepackage{color}
\usepackage[normalem]{ulem}
\usepackage{url}
\usepackage{bm}
\hypersetup{colorlinks=true, linkcolor=darkblue, citecolor=darkblue, urlcolor=darkblue}
\hypersetup{linktocpage}
\definecolor{darkblue}{RGB}{16,78,139}
\definecolor{darkgreen}{rgb}{0.04, 0.7, 0.2}
\newcommand{\beq}{\begin{equation}}
\newcommand{\eeq}{\end{equation}}
\newcommand{\beqn}{\begin{eqnarray}}
\newcommand{\eeqn}{\end{eqnarray}}
\newcommand{\nn}{\nonumber}

\newcommand{\Meff}{M_{\rm eff}}
\newcommand{\Qeff}{Q_{\rm eff}}
\newcommand{\Tr}{\mathcal{T}_{\hat r}}
\newcommand{\Tp}{\mathcal{T}_{\perp}}
\newcommand{\h}[1]{\hat{#1}}

\begin{document}
\title{Swallowed whole or torn apart? \\Tidal disruption of charged bodies by charged black holes}

\author{Victor F. C. Vieira}
\email{victor.vieira@icen.ufpa.br}
\affiliation{Programa de Pós-Graduação em Física, Universidade Federal do Par\'{a}, 66075-110, Belém, PA, Brazil}

\author{Caio F. B. Macedo}
\email{caiomacedo@ufpa.br}
\affiliation{Faculdade de F\'{i}sica, Campus Salin\'{o}polis, Universidade Federal do Par\'{a}, 68721-000, Salin\'{o}polis, Par\'{a}, Brazil}\affiliation{Programa de Pós-Graduação em Física, Universidade Federal do Par\'{a}, 66075-110, Belém, PA, Brazil}

\author{Leandro A. Oliveira}
\email{laoliveira@ufpa.br}
\affiliation{Faculdade de F\'{i}sica, Campus Salin\'{o}polis, Universidade Federal do Par\'{a}, 68721-000, Salin\'{o}polis, Par\'{a}, Brazil}

\author{Jeferson de Oliveira}
\email{jeferson.oliveira@ufmt.br}
\affiliation{Instituto de F\'{i}sica, Universidade Federal 
de Mato Grosso, 78060-900, Cuiab\'{a}, MT, Brazil}

\begin{abstract}
Dark matter charged under a hidden $U(1)$ with a massless dark photon, including minicharged models, allows both black holes and dark compact objects to carry charge-to-mass ratios of order unity. We study the tidal disruption of such charged, self-gravitating configuration falling radially into a Reissner-Nordstr\"om black hole. The relevant relative-acceleration equation is the worldline-deviation equation of the Lorentz-force law. In the Fermi-Walker comoving frame we obtain the exact tidal tensor, which can be described by an effective mass and charge involving both configurations. It coincides with that of a neutral body in a fictitious Reissner-Nordstr\"om geometry with mass $\Meff=M-\kappa\epsilon Q$ and squared charge $\Qeff^2=(1-\kappa^2)Q^2$, where $\kappa$ is the body's charge-to-mass ratio and $\epsilon$ its energy per unit mass. Including the mutual gravitational and Coulomb interactions, the ratio of tidal to binding forces depends on $\kappa$ and $\epsilon$ only through $g=(1-\kappa\epsilon Q/M)/(1-\kappa^2)$.
Far from the hole, like-sign charges with $0<\kappa<\epsilon Q/M$ shrink the Roche radius. Near the horizon, reducing the radial stretching can expose the body to transverse stretching, which bounds the useful charges from below as well. For infall from rest at infinity, the horizon potential $Q/r_+$ minimizes the Hills mass up to $Q/M\simeq0.951$ and halves it for $Q=0.9M$; at higher black hole charges, transverse stretching near the horizon shifts the optimum. Boosted infall can lower the Hills mass further, and opposite-sign charges always make disruption easier than for a neutral body. An interacting charged binary integrated in the comoving frame confirms these trends. We discuss the prospects of our results for dark-sector realization of charged objects.

\end{abstract}

\maketitle


\section{Introduction}
\label{sec:intro}
An extended body falling into a black hole is usually stretched along the direction of motion and squeezed in the transverse directions. Whether this tidal field tears the body apart before it crosses the horizon is decided by comparing the tidal acceleration with the body's self-binding, defining therefore the Roche (or tidal) radius. For stars and supermassive black holes this comparison also defines the Hills mass: above it the star crosses the horizon whole and no tidal-disruption flare is produced~\cite{Hills1975,Rees1988,Kesden2012}.

Electric charge plays no role in this problem for ordinary matter, which is nearly neutral~\cite{Gibbons1975,Zajacek2018}. The situation can be different in the dark sector. One of the simplest extensions of the dark-matter paradigm is a hidden $U(1)$ with a massless dark photon, under which dark-matter particles are charged~\cite{Ackerman2009,Feng2009,Agrawal2017}. Through kinetic mixing, the same particles may also carry a tiny electric charge (minicharged dark matter)~\cite{Holdom1986,Cardoso2016}. If part of the dark sector is dissipative it can cool and fragment, forming dark disks, dark stars and dark black holes~\cite{Kaplan2010,Fan2013,Shandera2018}. Because dark matter is nearly collisionless, it is very inefficient at neutralizing charged black holes. Black holes can then carry dark charges up to the extremal value~\cite{Cardoso2016}, a possibility now tested with gravitational waves~\cite{Bozzola2021,Gupta2021} and black hole imaging~\cite{Kocherlakota2021,Vagnozzi2023}. The metric of such a hole is Reissner-Nordstr\"om (RN), with $Q$ the dark charge. A dark compact object falling into it feels both gravity and the dark Coulomb force.

The tidal field of the Reissner-Nordstr\"om (RN) geometry acting on \emph{neutral} bodies has been worked out in detail~\cite{gad,artigo2,Crispino2016}. The black hole charge weakens the radial stretching, and near the horizon of a nearly extremal hole it can even turn it into compression~\cite{Crispino2016}. RN black holes are also a standard theoretical laboratory for absorption and scattering of fields~\cite{PhysRevD.80.104026,prd84_084048,PhysRevD.90.064027}. Here we ask what changes when the falling configuration is itself charged under the same $U(1)$, as in the dark-sector scenarios above. Three new ingredients appear:
\begin{enumerate}
\item[(i)] Each constituent follows the Lorentz-force law instead of a geodesic, so the relative acceleration between neighbouring constituents contains the \emph{gradient} of the black hole electric field, together with inertial terms associated with the non-geodesic motion of the reference worldline~\cite{Balakin2000,Kerner2001,Puetzfeld2016}.
\item[(ii)] The centre of mass is accelerated, so the natural ``comoving'' frame is Fermi-Walker transported rather than parallel transported. The kinematics of accelerated frames then produces a stretching term familiar from Bell's spaceship paradox~\cite{DewanBeran1959,Bell1987}.
\item[(iii)] The constituents repel each other electrically, which weakens the self-binding. A like-sign charge therefore reduces the external tidal stretching (the black hole repels the near side more strongly than the far side) and also weakens the glue that holds the body together.
\end{enumerate}
The question is which effect wins: can the Lorentz force shrink the Roche radius enough to keep the configuration cohesive until it crosses the horizon?

We address this question for radial infall. Our main results are:
(a) the comoving tidal tensor of a uniformly charged configuration in RN is identical to the geodesic tidal tensor of a fictitious RN geometry with effective parameters $\Meff=M-\kappa\epsilon Q$ and $\Qeff^2=(1-\kappa^2)Q^2$ [Eqs.~\eqref{eq:Tr}-\eqref{eq:Tp}];
(b) once self-gravity and self-repulsion are included, cohesion depends on the charges and energy only through the single number $g=\Meff/[(1-\kappa^2)M]$ [Eq.~\eqref{eq:criterion_g}];
(c) far from the hole the Lorentz force shrinks the Roche radius when $g<1$, i.e.\ for like-sign charges with $\kappa<\epsilon Q/M$; near the horizon transverse stretching also bounds $g$ from below, and the Hills mass is lowered exactly when $g$ lies in the window of Eq.~\eqref{eq:window}; for infall from rest at infinity the optimum is $\kappa_\ast=Q/r_+$ up to $Q/M\simeq0.951$, and the Hills mass can be lowered by up to a factor of about two (Table~\ref{tab:hills});
(d) the outcome for a given body is summarized by a phase diagram in the plane of black hole and body charges, which shifts towards smaller black hole charges for boosted infall (Fig.~\ref{fig:phasemap}).
We also identify the conditions under which the tidal tensor vanishes identically, in a similar fashion to the Majumdar-Papapetrou equilibrium~\cite{Majumdar1947,Papapetrou1947}.

We then confront these results with dark-sector models (Sec.~\ref{sec:darksector}). A macroscopic body can have $\kappa=\mathcal{O}(1)$ only if its charge carriers have a dark force of gravitational strength, $\alpha_{\rm D}\lesssim(m/M_{\rm Pl})^2$. A black hole charged by accreting the same population that later falls into it, with the same specific energy, satisfies $Q/M\leq\kappa/\epsilon$, hence $g\geq1$: such ``self-charged'' holes never help cohesion. Taking current bounds on black hole charges and on long-range dark-matter forces as benchmarks, the Hills mass for infall from rest can be lowered by at most $\simeq30\%$ if $Q\lesssim0.8M$, or $\simeq23\%$ if also $\kappa\leq0.3$.

The paper is organized as follows. Section~\ref{sec:motion} reviews radial charged-particle motion in RN and introduces the effective geometry description. Section~\ref{sec:deviation} derives the deviation equation in the comoving Fermi-Walker frame and obtains the tidal tensor. Section~\ref{sec:solutions} discusses solutions for non-interacting constituents. Section~\ref{sec:roche} adds self-interaction and analyses the Roche radius and the Hills mass, including a dynamical test with an interacting binary. Section~\ref{sec:darksector} discusses dark-sector realizations and the restrictions they impose. Section~\ref{sec:discussion} discusses the remaining assumptions, and Sec.~\ref{sec:conclusions} concludes. Throughout we use $G=c=1$, Gaussian units for the electromagnetic field, and signature $(+,-,-,-)$. In these units a charge-to-mass ratio $\kappa=1$ corresponds to $q/\mu=\sqrt{4\pi\varepsilon_0 G}\simeq 8.6\times10^{-11}\,{\rm C/kg}$ for electric charge. For a particle of mass $m$ and coupling $\alpha_{\rm D}$ under a dark $U(1)$ it corresponds to $\sqrt{\alpha_{\rm D}}M_{\rm Pl}/m=1$. 

\section{Reissner-Nordstr\"om black hole and radial motion of a charged particle}
\label{sec:motion}
The line element of a static charged black hole is (see ~\cite{Chand} for a textbook material on the subject)
\beq
ds^2 = f(r)\,dt^2 - f(r)^{-1}dr^2 - r^2(d\theta^2 + \sin^2\theta\, d\phi^2),
\label{line_RN}
\eeq
with
\beq
f(r) = 1-\frac{2M}{r} +\frac{Q^2}{r^2},
\label{lapse}
\eeq
where $M$ and $Q$ are the mass and charge of the black hole. The roots of $f$ give the event and Cauchy horizons~\cite{artigo7},
\beq
r_{\pm} = M\pm \sqrt{M^2-Q^2}.
\label{rh+-}
\eeq


The electromagnetic potential and field strength are
\beq
A_\mu=\left(\frac{Q}{r},0,0,0\right),\qquad F_{\mu\nu}\equiv\partial_\mu A_\nu-\partial_\nu A_\mu ,
\eeq
so that the only independent non-vanishing component is $F_{tr}=-F_{rt}=Q/r^2$. A static observer measures a radial electric field $E^{\h r}=Q/r^2$, pointing outward for $Q>0$.

A test particle of rest mass $\mu_{\rm p}$ and charge $q$ is described by the Lagrangian
\beq
{\mathcal L}=\frac{1}{2}g_{\mu\nu}u^\mu u^\nu+\kappa A_\mu u^\mu,\qquad \kappa\equiv\frac{q}{\mu_{\rm p}},
\label{lagrangian}
\eeq
where $u^{\mu}=dx^{\mu}/d\tau$ and $\tau$ is proper time. The Euler-Lagrange equations give the Lorentz force law
\beq
a^\mu\equiv u^\nu\nabla_\nu u^\mu=\kappa F^{\mu}{}_{\nu} u^{\nu}.
\label{eq:lorentz}
\eeq
With this sign convention like charges ($\kappa Q>0$) repel.

Staticity of the Lagrangian gives the conserved energy per unit rest mass,
\beq
    \epsilon\equiv\frac{E}{\mu_{\rm p}}=f\,\frac{dt}{d\tau}+\frac{\kappa Q}{r},
\eeq
which includes the electrostatic potential energy. For radial motion it is convenient to define
\beq
X(r)\equiv\epsilon-\frac{\kappa Q}{r}=f\frac{dt}{d\tau},\qquad P(r)\equiv\sqrt{X^2-f}=-\frac{dr}{d\tau},
\label{eq:XP}
\eeq
so that the 4-velocity of an infalling particle reads
\beq
u^{\mu}=\left(\frac{X}{f},\,-P,\,0,\,0\right).
\label{4-veln}
\eeq
Outside the horizon, $X/\sqrt{f}$ is the Lorentz factor of the particle relative to the local static observer. If the particle is released at $r_0$ with velocity $V_0$ measured by that observer, then
\beq
\epsilon=\sqrt{\frac{f(r_0)}{1-V_0^2}}+\frac{\kappa Q}{r_0}.
\label{Energy}
\eeq
Expanding $P^2$ one finds a useful rewriting of the radial equation:
\beqn
\left(\frac{dr}{d\tau}\right)^2&=&\epsilon^2-f_{\rm eff}(r),~ f_{\rm eff}\equiv1-\frac{2\Meff}{r}+\frac{\Qeff^2}{r^2},\label{eq:feff}\\
\Meff&\equiv& M-\kappa\epsilon Q,\qquad \Qeff^2\equiv(1-\kappa^2)Q^2 ,\label{eq:effparams}
\eeqn
and, differentiating,
\beq
\frac{d^2r}{d\tau^2}=-\frac{\Meff}{r^2}+\frac{\Qeff^2}{r^3}=-\frac{f_{\rm eff}'}{2}.
\label{eq:rddot}
\eeq
The radial motion of a charged particle with energy $\epsilon$ in RN $(M,Q)$ is therefore kinematically identical to radial \emph{geodesic} motion, with the same $\epsilon$, in a fictitious RN geometry with parameters $(\Meff,\Qeff)$. Note that $\Meff$ depends on the energy and that $\Qeff^2<0$ for $|\kappa|>1$. The fictitious geometry only describes the radial dynamics; the horizon, where the body leaves the outside world, is still at $r_+$ of the true metric.

Two remarks on kinematics will matter later. First, matter released from rest at $r_0$ falls only if $\ddot r(r_0)<0$, i.e.\ $\Meff r_0>\Qeff^2$.  For $\kappa Q\gtrsim M$ the electric repulsion wins and the configuration does not fall unless it is thrown in. Second, matter coming from rest at infinity has $\epsilon=1$.

Defining $\lambda = Q/M$, in the case of $|\kappa|<1$ and $\lambda<1$ it always reaches the horizon, and so does any matter with $\epsilon\geq1$, since $\epsilon^2-f_{\rm eff}$ grows with $\epsilon$ for $\epsilon>\kappa\lambda M/r$.

\section{Tidal forces on charged constituents in radial infall}
\label{sec:deviation}
\subsection{Deviation equation for the Lorentz force law}

Consider a one-parameter family of worldlines $x^\mu(\tau,\sigma)$, each a solution of Eq.~\eqref{eq:lorentz} with the \emph{same} charge-to-mass ratio $\kappa$. Let $u^\mu=\partial_\tau x^\mu$ and let $\xi^\mu=\partial_\sigma x^\mu$ be the connecting (deviation) vector. Since $[u,\xi]=0$, we have $D\xi^\mu/d\tau=\xi^\nu\nabla_\nu u^\mu$. Differentiating once more and commuting covariant derivatives gives~\cite{Balakin2000,Kerner2001,Puetzfeld2016}
\begin{align}
\frac{D^2\xi^\mu}{d\tau^2} =& -R^{\mu}{}_{\alpha\nu\beta}u^{\alpha}\xi^{\nu}u^{\beta}\nn\\
&+\kappa\,\xi^\nu\nabla_\nu F^{\mu}{}_{\alpha}\,u^\alpha+\kappa F^{\mu}{}_{\alpha}\frac{D\xi^\alpha}{d\tau},
\label{Deviation2}    
\end{align}
with $R^{\mu}{}_{\alpha\nu\beta}=\partial_\nu\Gamma^\mu_{\beta\alpha}-\partial_\beta\Gamma^\mu_{\nu\alpha}+\Gamma^\mu_{\nu\lambda}\Gamma^\lambda_{\beta\alpha}-\Gamma^\mu_{\beta\lambda}\Gamma^\lambda_{\nu\alpha}$. 
A couple of remarks are in order.
i) If the charge-to-mass ratio varies across the body, $\kappa\to\kappa+\delta\kappa$, Eq.~\eqref{Deviation2} gets the extra term $\delta\kappa\,F^\mu{}_\alpha u^\alpha$. This term does not grow with the separation. It is a differential (charge-segregation) force, not a tide; see Sec.~\ref{sec:discussion}.
ii) Unlike the geodesic case, $u_\mu\xi^\mu$ is \emph{not} conserved:
\beq
\frac{d}{d\tau}(u_\mu\xi^\mu)=a_\mu\xi^\mu .
\label{eq:udotxi}
\eeq
One therefore cannot impose $\xi^{\h 0}=0$ at all times. Physically, the proper-time clocks of neighbouring accelerated particles drift out of synchronization with respect to the comoving simultaneity surfaces, as in the Rindler case. The physically meaningful separation is the spatial projection of $\xi$ onto the rest frame of the reference particle. To first order in $\xi$ these are the spatial frame components $\xi^{\h i}$ introduced below.

\subsection{Comoving Fermi-Walker frame}

We use the tetrad
\beqn
\h{e}_{\h 0}{}^{\mu} &=& \left(\frac{X}{f},\,-P,\,0,\,0\right)=u^\mu,\nn\\
\h{e}_{\h 1}{}^{\mu} &=& \left(-\frac{P}{f},\,X,\,0,\,0\right),\nn\\
\h{e}_{\h 2}{}^{\mu} &=& \frac{1}{r}\left(0,\,0,\,1,\,0\right),\nn\\
\h{e}_{\h 3}{}^{\mu} &=& \frac{1}{r\sin\theta}\left(0,\,0,\,0,\,1\right),
\label{tetrad}
\eeqn
which satisfies $g_{\mu\nu}\h e_{\h a}{}^\mu\h e_{\h b}{}^\nu=\eta_{\h a\h b}$ inside and outside the horizon. Here $\h e_{\h 1}$ points radially outward in the rest frame of the particle. In this frame the field is purely radial and electric, with $F_{\h0\h1}=Q/r^2$ for every $\epsilon$, because a radial electric field is invariant under radial boosts. The proper acceleration is therefore radial,
\beq
a^\mu=\alpha\,\h e_{\h1}{}^\mu,\qquad \alpha\equiv\frac{\kappa Q}{r^2}.
\label{eq:alpha}
\eeq
The tetrad is \emph{not} parallel transported along the accelerated worldline. A direct computation gives
\beq
\frac{D\h e_{\h 0}}{d\tau}=\alpha\,\h e_{\h 1},\qquad\frac{D\h e_{\h 1}}{d\tau}=\alpha\,\h e_{\h 0},\qquad \frac{D\h e_{\h 2}}{d\tau}=\frac{D\h e_{\h 3}}{d\tau}=0,
\label{eq:FW}
\eeq
which is exactly Fermi-Walker transport. The frame~\eqref{tetrad} is the non-rotating proper reference frame of the accelerated observer~\cite{ManasseMisner1963,NiZimmermann1978}. Only for $\kappa=0$ does it reduce to the parallel propagated frame as in~\cite{artigo2,Crispino2016}.

The frame components of the curvature and of the field gradient needed in Eq.~\eqref{Deviation2} are (see Appendix~\ref{app:components})
\beqn
R^{\h 1}{}_{\h 0\h 1\h 0}&=&\frac{f''}{2},\qquad R^{\h 2}{}_{\h 0\h 2\h 0}=R^{\h 3}{}_{\h 0\h 3\h 0}=\frac{f'}{2r},\label{eq:riemannframe}\\
\nabla_{\h 1}F_{\h0\h1}&=&-\frac{2QX}{r^3},\qquad \nabla_{\h 2}F_{\h0\h2}=\nabla_{\h 3}F_{\h0\h3}=\frac{QX}{r^3},\nn\\
\nabla_{\h 0}F_{\h0\h1}&=&\frac{2QP}{r^3}=\frac{1}{\kappa}\frac{d\alpha}{d\tau}.\label{eq:gradFframe}
\eeqn
The curvature components do not depend on $\epsilon$: the RN tidal field is invariant under radial boosts. The gradient components are proportional to $X$. Outside the horizon, $X=\gamma\sqrt{f}$, with $\gamma$ the Lorentz factor relative to static observers, and $\nabla_{\h r}F_{\h t\h r}=-2Q\sqrt{f}/r^3$ in the static frame. The comoving gradient is therefore the static one enhanced by $\gamma$. This reflects the Lorentz contraction of the field profile along the motion and the transformation $E'_\perp=\gamma E_\perp$ of the off-axis field. Electric tides grow with the infall energy, while gravitational ones do not.

\subsection{Tidal tensor}

Defining $\xi=\xi^{\h a}\h e_{\h a}$ and using Eq.~\eqref{eq:FW},
\beqn
\left(\frac{D\xi}{d\tau}\right)^{\h 0}&=&\dot\xi^{\h 0}+\alpha\xi^{\h 1},\qquad
\left(\frac{D\xi}{d\tau}\right)^{\h 1}=\dot\xi^{\h 1}+\alpha\xi^{\h 0},\nn\\
\left(\frac{D\xi}{d\tau}\right)^{\h i}&=&\dot\xi^{\h i}\quad(i=2,3),
\eeqn
where a dot denotes $d/d\tau$. Since $u_\mu D\xi^\mu/d\tau=u_\mu\xi^\nu\nabla_\nu u^\mu=0$, the temporal component obeys
\beq
\dot\xi^{\h 0}=-\alpha\,\xi^{\h 1},
\label{eq:xi0}
\eeq
which is Eq.~\eqref{eq:udotxi} in frame form. Projecting Eq.~\eqref{Deviation2} on $\h e_{\h 1}$ and using $\kappa\nabla_{\h 0}F_{\h0\h1}=\dot\alpha$, the terms proportional to $\xi^{\h 0}$ cancel identically. The velocity dependent term $\kappa F^{\h1}{}_{\h a}(D\xi/d\tau)^{\h a}$ vanishes because $(D\xi/d\tau)^{\h 0}=0$, and there is no magnetic field in this frame. The result is
\beqn
\ddot\xi^{\h 1}&=&\left[-\frac{f''}{2}-\frac{2\kappa QX}{r^3}+\alpha^2\right]\xi^{\h 1}\equiv\Tr\,\xi^{\h 1},\label{eq:radial_raw}\\
\ddot\xi^{\h i}&=&\left[-\frac{f'}{2r}+\frac{\kappa QX}{r^3}\right]\xi^{\h i}\equiv\Tp\,\xi^{\h i}\qquad(i=2,3).\label{eq:angular_raw}
\eeqn
The three terms in the radial eigenvalue of Eq. (\ref{eq:radial_raw}) have distinct origins: curvature, field gradient and the inertial term $\alpha^2$ produced by the Fermi-Walker rotation of $(\h e_{\h0},\h e_{\h1})$. Inserting $f$ and $X$,  the quantities $\Tr\,$ and $\Tp\,$ in Eqs.~\eqref{eq:radial_raw}-\eqref{eq:angular_raw} take the simple form
\beqn
\Tr&=&\frac{2M}{r^3}-\frac{3Q^2}{r^4}-\frac{2\kappa\epsilon Q}{r^3}+\frac{3\kappa^2Q^2}{r^4}\nn\\
&=&\frac{2\Meff}{r^3}-\frac{3\Qeff^2}{r^4},\label{eq:Tr}\\
\Tp&=&-\frac{M}{r^3}+\frac{Q^2}{r^4}+\frac{\kappa\epsilon Q}{r^3}-\frac{\kappa^2Q^2}{r^4}\nn\\
&=&-\frac{\Meff}{r^3}+\frac{\Qeff^2}{r^4}.\label{eq:Tp}
\eeqn

We verified Eqs.~\eqref{eq:Tr} and \eqref{eq:Tp} in two independent ways. First, symbolically with SymPy~\cite{Meurer2017}: we computed the Christoffel symbols, the Riemann tensor and $\nabla F$ of the RN solution in coordinates, contracted them as in Eq.~\eqref{Deviation2}, projected the result onto the tetrad~\eqref{tetrad}, and added the Fermi-Walker terms of Eq.~\eqref{eq:FW}. Second, numerically: we integrated the exact equation of motion~\eqref{eq:lorentz} for pairs of neighbouring charged particles released from rest at nearby radii, with the adaptive Runge-Kutta (Dormand-Prince) integrator of SciPy~\cite{Virtanen2020} at relative tolerance $10^{-12}$, projected their equal-$\tau$ connecting vector onto the comoving tetrad, and compared it with the solution of Eq.~\eqref{eq:radial_raw}. The residual scales linearly with the initial separation, as expected for a first-order quantity. The codes used for this and all other numerical results of this paper are available from the authors upon request.

\subsubsection{Tidal tensor properties}

\emph{Effective geometry.} The tidal tensor of the charged congruence equals the geodesic tidal tensor of the fictitious RN geometry with parameters $(\Meff,\Qeff)$ of Eq.~\eqref{eq:effparams}. This matches Eq.~\eqref{eq:rddot}: $\Tr=\partial\ddot r/\partial r|_\epsilon$ and $\Tp=\ddot r/r$. For $\kappa=0$ we recover the results of Refs.~\cite{gad,Crispino2016}.

\emph{Newtonian limit.} For $r\gg M$ and $\epsilon\simeq1$, $\Tr\simeq2(M-\kappa Q)/r^3$ and $\Tp\simeq-(M-\kappa Q)/r^3$. The Newtonian and Coulomb potentials of the hole simply add, $\Phi=-(M-\kappa Q)/r$. A like-sign charge weakens both the radial stretching and the transverse squeezing.

\emph{The Bell term.} In flat spacetime with a uniform electric field, Eq.~\eqref{eq:radial_raw} reduces to $\ddot\xi^{\h1}=\alpha^2\xi^{\h1}$, i.e.\ $\xi^{\h1}=\xi^{\h1}_0\cosh\alpha\tau$. Two particles with equal proper acceleration, initially at rest, keep a constant separation in the lab frame, so their proper separation grows as $\gamma$: this is Bell's spaceship paradox~\cite{DewanBeran1959,Bell1987}. The term $\alpha^2=\kappa^2Q^2/r^4$ always stretches, whatever the relative sign of the charges. It can also be obtained from the proper-reference-frame metric $g_{00}\simeq(1+\bm a\cdot\bm x)^2$ of the accelerated observer~\cite{NiZimmermann1978}: the neighbour's clock runs faster by $(1+\alpha\xi^{\h1})$, so its proper acceleration looks larger by $(1+\alpha\xi^{\h1})^2$ in Fermi time (Appendix~\ref{app:fermi}).

\emph{Boost dependence.} Through $\Meff$ the tides depend on the energy. A faster infall enhances the electric tidal field by the factor $\gamma$ discussed above, while the gravitational one is unchanged.

\emph{Sign structure.} The eigenvalues~(\ref{eq:Tr}) and~(\ref{eq:Tp}) change sign at radii fixed by the single length
\beq
s\equiv\frac{\Qeff^2}{\Meff},
\label{eq:s}
\eeq
as summarized in Table~\ref{tab:signs}. Two features matter for what follows. First, for self-bound matter ($|\kappa|<1$) with $\Meff>0$ the radial stretching peaks at $r_m=2s$, with value $\Meff^4/16\Qeff^6$, and in the window $s<r<3s/2$ the body is compressed in every direction. Second, for $\Meff\leq0$ the usual ``spaghettification'' is replaced at all radii by ``pancaking'', i.e.\ radial compression with transverse stretching. For $\kappa=0$, $s=Q^2/M$, and these sign changes reduce to the well-known RN ``repulsion''~\cite{artigo4,artigo5,artigo6}.

\begin{table}[t]
\caption{Sign structure of the comoving tidal eigenvalues~\eqref{eq:Tr}-\eqref{eq:Tp}: ``$+$'' denotes stretching, ``$-$'' compression, and $s=\Qeff^2/\Meff$ [Eq.~\eqref{eq:s}]. Note that $\Qeff^2>0\Leftrightarrow|\kappa|<1$ and $\Meff>0\Leftrightarrow\kappa\epsilon Q<M$. Only the first block describes self-bound configurations; the last block applies to non-interacting charged matter only.}
\label{tab:signs}
\begin{ruledtabular}
\begin{tabular}{llccl}
Parameters & Radii & $\Tr$ & $\Tp$ & Deformation\\
\hline
\multicolumn{5}{l}{\textit{$|\kappa|<1$ $(\Qeff^2>0)$}}\\
$\Meff>0$ & $r>3s/2$ & $+$ & $-$ & spaghettification\\
 & $s<r<3s/2$ & $-$ & $-$ & compression\\
 & $r<s$ & $-$ & $+$ & pancaking\\
$\Meff\leq0$ & all $r$ & $-$ & $+$ & pancaking\\
\hline
\multicolumn{5}{l}{\textit{$|\kappa|=1$ ($\Qeff=0$)}}\\
$\Meff>0$ & all $r$ & $+$ & $-$ & spaghettification\\
$\Meff<0$ & all $r$ & $-$ & $+$ & pancaking\\
$\Meff=0$ & all $r$ & $0$ & $0$ & no tides\\
\hline
\multicolumn{5}{l}{\textit{$|\kappa|>1$ ($\Qeff^2<0$)}}\\
$\Meff\geq0$ & all $r$ & $+$ & $-$ & spaghettification\\
$\Meff<0$ & $r>3s/2$ & $-$ & $+$ & pancaking\\
 & $s<r<3s/2$ & $+$ & $+$ & stretching\\
 & $r<s$ & $+$ & $-$ & spaghettification\\
\end{tabular}
\end{ruledtabular}
\end{table}

\emph{Vanishing tides.} For $\kappa=1$ and $\epsilon=M/Q$ one has $\Meff=\Qeff=0$. The tidal tensor then vanishes identically and the infall proceeds at constant $dr/d\tau=-\sqrt{M^2/Q^2-1}$. For $Q=M$ this is the static Majumdar-Papapetrou equilibrium of extremal charged dust~\cite{Majumdar1947,Papapetrou1947}; for $Q<M$ it is its moving counterpart.

\emph{Trace.} $\Tr+2\Tp=-(1-\kappa^2)Q^2/r^4$. The electric-gradient part is traceless (Gauss's law in vacuum), and the Bell term partially compensates the focusing produced by the electromagnetic energy density.

\begin{figure*}[t]
\centering
\includegraphics[width=\textwidth]{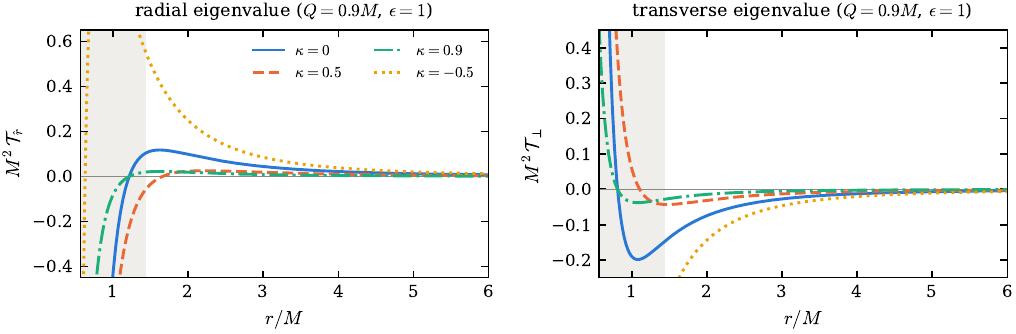}
\caption{Radial (left) and transverse (right) tidal eigenvalues, Eqs.~\eqref{eq:Tr}-\eqref{eq:Tp}, in the comoving frame of charged matter falling from rest at infinity ($\epsilon=1$) into an RN black hole with $Q=0.9M$. The shaded band is the region between the horizons. Like-sign charges ($\kappa>0$) weaken the radial stretching outside the horizon; opposite charges ($\kappa<0$) strengthen it. All four transverse eigenvalues are negative at and outside $r_+$; for $\kappa=0.9$ the transverse eigenvalue changes sign at $r=s=0.81M$, between the horizons (``pancaking'' inside the hole).}
\label{fig:eigen}
\end{figure*}

Figure~\ref{fig:eigen} shows $\Tr$ and $\Tp$ for $Q=0.9M$ and $\epsilon=1$. Outside the horizon, like-sign charges lower the radial stretching substantially; for $\kappa=0.5$ it is already a small fraction of the neutral value. Opposite-sign charges enhance it. At this black hole charge no self-bound body falling from rest at infinity is stretched transversally outside the hole: the transverse eigenvalue at $r_+$ is positive only for $g<\lambda^2M/r_+=0.564$ [with $g$ defined in Eq.~\eqref{eq:g}], whereas infall from rest has $g\geq r_+/2M=0.718$ [Eq.~\eqref{eq:kstar}].

\section{Deviation vectors of non-interacting constituents}
\label{sec:solutions}
Using $d/d\tau=\dot r\,d/dr$ together with Eqs.~\eqref{eq:feff} and \eqref{eq:rddot}, the deviation equations become ordinary differential equations in $r$:
\beq
\left(\epsilon^2-f_{\rm eff}\right)\frac{d^2\xi^{\h a}}{dr^2}-\frac{f_{\rm eff}'}{2}\frac{d\xi^{\h a}}{dr}-\mathcal{T}_{\h a}\,\xi^{\h a}=0,\qquad \h a=\h1,\h2,\h3,
\label{eq:dev_r}
\eeq
with $\mathcal{T}_{\h1}=\Tr$ and $\mathcal{T}_{\h2}=\mathcal{T}_{\h3}=\Tp$. Since $\Tr=\partial\ddot r/\partial r$ and $\Tp=\ddot r/r$, both equations can be solved in closed form. One solution of each is known, and a second follows by reduction of order:
\beqn
\xi^{\h 1}&=&\dot r\left[c_1+c_2\int\frac{d\tau}{\dot r^{2}}\right],\label{eq:sol_radial}\\
\xi^{\h i}&=&r\left[c_3+c_4\int\frac{d\tau}{r^{2}}\right].\label{eq:sol_angular}
\eeqn
The solution $\xi^{\h1}\propto\dot r$ connects two particles on the same orbit displaced along the static Killing direction. For constituents released together from rest on neighbouring radial lines, $c_4=0$, so
\beq
\xi^{\h i}(r)=\xi^{\h i}_0\,\frac{r}{r_0}\qquad\text{for every }\kappa.
\label{eq:angular_exact}
\eeq
This holds exactly, because both particles share $\epsilon$ and hence $r(\tau)$. For the radial separation of constituents released simultaneously from rest, the initial data are $\xi^{\h1}(0)=\xi^{\h1}_0$, $\dot\xi^{\h1}(0)=0$, $\xi^{\h0}(0)=0$, and $\xi^{\h0}$ then evolves according to Eq.~\eqref{eq:xi0}. Since $\dot r(0)=0$ the integral in Eq.~\eqref{eq:sol_radial} is improper, and we simply integrate Eq.~\eqref{eq:radial_raw} numerically.

\begin{figure*}[t]
\centering
\includegraphics[width=\textwidth]{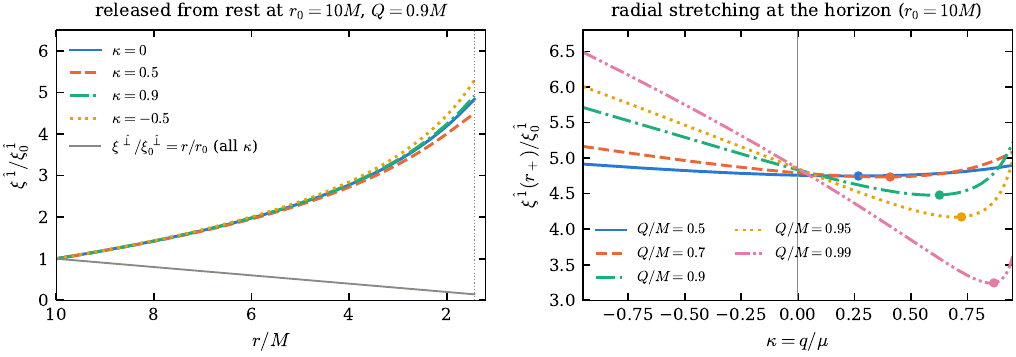}
\caption{Left: radial deviation of non-interacting charged constituents released from rest at $r_0=10M$ in an RN black hole with $Q=0.9M$, down to the horizon (dotted vertical line). The thin grey line is the exact transverse solution~\eqref{eq:angular_exact}, which does not depend on $\kappa$. Right: radial deviation accumulated at the horizon, $\xi^{\h1}(r_+)/\xi^{\h1}_0$, as a function of $\kappa$ for several black hole charges and the same release. Dots mark $\kappa_\ast=Q/r_+$, Eq.~\eqref{eq:kstar}, close to which the stretching is smallest.}
\label{fig:deviation}
\end{figure*}

The left panel of Fig.~\ref{fig:deviation} shows that, as a function of $r$, the radial stretching of \emph{non-interacting} constituents depends only mildly on $\kappa$. The reason is an exact scaling. For release from rest at $r_0$ one has $\epsilon^2=f_{\rm eff}(r_0)$, so
\beq
\epsilon^2-f_{\rm eff}(r)=2\Meff\left(\frac1r-\frac1{r_0}\right)-\Qeff^2\left(\frac1{r^2}-\frac1{r_0^2}\right).
\label{eq:rdot_rest}
\eeq
Every coefficient of Eq.~\eqref{eq:dev_r} is then linear in $(\Meff,\Qeff^2)$, and $\Meff$ drops out after dividing by it. The solution $\xi^{\h1}(r)/\xi^{\h1}_0$ therefore depends on $\kappa$ and $\epsilon$ only through the length $s=\Qeff^2/\Meff$ of Eq.~\eqref{eq:s}, the same length that sets the sign changes in Table~\ref{tab:signs}. In terms of the parameter $g$ defined in Eq.~\eqref{eq:g} below, $s=Q^2/(gM)$. Weaker tides are exactly compensated by a slower fall. What changes with $\kappa$ is the strength of the $Q^2$ terms relative to the $M$ terms, measured by $s$, and the proper time over which the stretching accumulates. A larger $s$ means more radial compression close to the horizon and hence less stretching. We checked numerically that two values of $\kappa$ with the same $s$ give the same $\xi^{\h1}(r_+)$ to six digits; both were obtained by integrating Eq.~\eqref{eq:radial_raw} along the infall with the integrator described in Sec.~\ref{sec:deviation}.

The right panel of Fig.~\ref{fig:deviation} shows the stretching accumulated at the horizon. The curves are not monotonic in $\kappa$. 

Each curve has a single minimum close to $\kappa_\ast=Q/r_+$, where $g$ is smallest and $s$ largest [cf.\ Eq.~\eqref{eq:kstar}]. At finite $r_0$ the exact minimizer of $g$ is $\kappa=a/(c+\sqrt{c^2-a^2})$, with $a=\lambda\sqrt{f(r_0)}$ and $c=1-\lambda^2M/r_0$; it tends to $Q/r_+$ as $r_0\to\infty$, and equals $0.597$ for $Q=0.9M$ and $r_0=10M$. Each returns to the neutral value when $g=1$, i.e.\ at $\kappa=\epsilon Q/M$, and lies above it for larger $\kappa$. This is why $\kappa=0.5$ lies below the neutral curve in the left panel, while $\kappa=0.9$ lies above it: for $r_0=10M$ and $Q=0.9M$, $\epsilon\simeq0.90+0.09\kappa$, and the crossing happens at $\kappa\simeq0.88$. The effect is small for moderate charges, at most $3\%$ for $Q=0.5M$. It grows near extremality, where $s$ becomes comparable to $r_+$.

For $Q=0.99M$ the stretching at the horizon ranges from $3.2$ (at $\kappa\simeq0.85$) to $6.5$ (at $\kappa=-0.95$) times its initial value, i.e.\ about $\pm33\%$ around the neutral value $4.85$. Like-sign charges with $0<\kappa<\epsilon Q/M$ reduce the stretching, and opposite-sign charges always increase it. This is the same condition that governs the Roche radius far from the hole in Sec.~\ref{sec:roche} [Eq.~\eqref{eq:helps}].

Whether the Lorentz force helps cohesion is nevertheless a question about the competition between the tides and the body's \emph{own} binding, whose dynamical time does not care about the fall. This is what we analyse next.

\section{Self-interaction and the Roche limit of charged configurations}
\label{sec:roche}
\subsection{Mutual forces in the comoving frame}

Consider two constituents with masses $\mu_1,\mu_2$ and charges $q_{1,2}=\kappa\mu_{1,2}$, separated by $\bm\ell$ in the comoving frame. We assume $|\bm\ell|\ll r$ (so the external field enters only through the tidal tensor), weak self-fields ($\mu_{1,2}/|\bm\ell|\ll1$), and slow relative motion (so the mutual interaction is Newtonian plus electrostatic force). 

Under these assumptions, the system can be regarded locally as an interacting two-body problem subject to the external gravitational and electromagnetic tidal field. A derivation of the corresponding effective relative motion
equation from the two body Lagrangian is presented in
Appendix~\ref{app:relative_motion}. The relative separation then obeys

\beq
\frac{d^2\ell^{\h i}}{d\tau^2}=\mathcal{T}^{\h i}{}_{\h j}\,\ell^{\h j}-(\mu_1+\mu_2)(1-\kappa^2)\frac{\ell^{\h i}}{|\bm\ell|^3},
\label{eq:pair}
\eeq
with $\mathcal{T}^{\h i}{}_{\h j}={\rm diag}(\Tr,\Tp,\Tp)$. For a uniformly charged homogeneous body of mass $m$, radius $R$ and charge $\kappa m$, the self-field inside is linear, so a fluid element at $\bm\xi$ feels
\beq
\ddot\xi^{\h i}=\mathcal{T}^{\h i}{}_{\h j}\,\xi^{\h j}-(1-\kappa^2)\frac{m}{R^3}\,\xi^{\h i}.
\label{eq:body}
\eeq
In both cases electric self-repulsion reduces the binding by the factor $(1-\kappa^2)$, and a self-bound configuration requires $|\kappa|<1$. Equation~\eqref{eq:body} describes the inward pull inside a homogeneous sphere of fixed density; a body in equilibrium also needs pressure or velocity dispersion, which we do not model. If the constituents had different charge-to-mass ratios, the uniform part of the Lorentz force would add $(\kappa_2-\kappa_1)Q/r^2$ to the outward acceleration of $\bm\ell=\bm x_2-\bm x_1$ (Appendix~\ref{app:relative_motion}), already at zeroth order in $\bm\ell$, and separate them. The uniform-$\kappa$ assumption is therefore essential.

\subsection{Cohesion criterion and Roche radius}

Following the standard tidal-disruption argument~\cite{Hills1975,Rees1988}, the configuration starts to be disrupted along a principal direction when the corresponding tidal eigenvalue exceeds the self-binding:
\beq
\max\left(\Tr,\Tp\right)\geq\eta\,(1-\kappa^2)\frac{m}{R^3}.
\label{eq:roche}
\eeq
Equation~\eqref{eq:roche} is an estimate of the onset of disruption, not of its completion. Here $\eta=\mathcal{O}(1)$ encodes the internal structure: $\eta=2$ reproduces the usual estimate $r_t=R(M/m)^{1/3}$ in the Newtonian regime, and $\eta=1$ is the natural choice for the pair~\eqref{eq:pair} with $m=\mu_1+\mu_2$, $R=|\bm\ell|$. We call the outermost radius where Eq.~\eqref{eq:roche} is first met during the infall the Roche radius $r_{\rm R}$, and introduce the dimensionless binding parameter
\beq
b\equiv\eta\,\frac{mM^2}{R^3}.
\eeq

The key observation is that both eigenvalues are proportional to $1-\kappa^2$:
\beqn
\Tr&=&(1-\kappa^2)\left[\frac{2gM}{r^3}-\frac{3Q^2}{r^4}\right],\nn\\
\Tp&=&(1-\kappa^2)\left[\frac{Q^2}{r^4}-\frac{gM}{r^3}\right],
\eeqn
where
\beq
g\equiv\frac{\Meff}{(1-\kappa^2)M}=\frac{1-\kappa\epsilon\lambda}{1-\kappa^2}.
\label{eq:g}
\eeq
The factor $(1-\kappa^2)$ therefore cancels in Eq.~\eqref{eq:roche}, which becomes
\beq
\max\left(\frac{2g}{x^3}-\frac{3\lambda^2}{x^4},\ \frac{\lambda^2}{x^4}-\frac{g}{x^3}\right)\geq b,\qquad x\equiv\frac{r}{M}.
\label{eq:criterion_g}
\eeq
This is a \emph{universality} property. The cohesion of a uniformly charged configuration depends on its charge and energy only through $g$, exactly as if a neutral body of the same compactness fell into a fictitious RN black hole of mass $gM$ and charge $Q$, but with the true horizon $r_+$. A neutral body has $g=1$.

\emph{Newtonian regime.} If $g>0$ and $gx_{\rm R}\gg\lambda^2$, with $x_{\rm R}=r_{\rm R}/M$, radial stretching dominates and
\beq
r_{\rm R}\simeq R\left(\frac{2gM}{\eta m}\right)^{1/3}=g^{1/3}\,r_{\rm R}^{(0)},
\label{eq:rR_newton}
\eeq
where $r_{\rm R}^{(0)}$ is the Roche radius of the same body without charge. In this regime the Lorentz force reduces the Roche radius if and only if $g<1$, i.e.\
\beq
0<\kappa<\epsilon\frac{Q}{M}.
\label{eq:helps}
\eeq
Like-sign charges help only if the body's charge-to-mass ratio is smaller than (roughly) that of the hole; opposite-sign charges always make things worse. For $g<0$, which requires $\epsilon\lambda>1$, the leading large-radius stretching is transverse, and $x_{\rm R}\simeq(-g/b)^{1/3}$ if $|g|x_{\rm R}\gg\lambda^2$; at $g=0$, $x_{\rm R}=(\lambda^2/b)^{1/4}$. Far from the hole the Roche radius is therefore smaller than the neutral one, $x_{\rm R}^{(0)}=(2/b)^{1/3}$, for $-2<g<1$. Equation~\eqref{eq:helps} ignores the transverse stretching close to the horizon, which matters near extremality; the exact condition for a lower Hills mass is Eq.~\eqref{eq:window} below. For $\epsilon=1$ the minimum of $g$ over $\kappa\in(-1,1)$ is attained at
\beqn
\kappa_\ast&=&\frac{1-\sqrt{1-\lambda^2}}{\lambda}=\frac{Q}{r_+},\nn\\
g_{\min}&=&\frac{1+\sqrt{1-\lambda^2}}{2}=\frac{r_+}{2M}.
\label{eq:kstar}
\eeqn
This charge-to-mass ratio, which minimizes $g$, equals the electrostatic potential of the horizon, $\Phi_{\rm H}=Q/r_+$. It also minimizes the Hills mass as long as radial stretching sets the threshold, i.e.\ for $Q/M\lesssim0.951$ (Sec.~\ref{sec:hills}). Bodies falling from rest at infinity can have their Newtonian Roche radius reduced at most by $(r_+/2M)^{1/3}\geq2^{-1/3}\simeq0.79$. For $\epsilon>1$, $g$ can be made arbitrarily small (or negative), so stronger reductions require relativistic injection.

\subsection{Crossing the horizon intact: the Hills mass}
\label{sec:hills}

A configuration crosses the horizon before the onset of disruption if Eq.~\eqref{eq:roche} is never met for $r\geq r_+$, i.e.\ if $b>b_{\rm crit}$ with
\beq
b_{\rm crit}=\mathcal{B}(g;\lambda)\equiv\max\left\{R_{\max},\ \frac{\lambda^2-gx_+}{x_+^4}\right\},
\label{eq:Bcrit}
\eeq
where $x_{\pm}=r_\pm/M$ and
\beq
R_{\max}=\begin{cases}\dfrac{g^4}{16\lambda^6}, & 0<gx_+\leq2\lambda^2,\\[3mm]
\max\left\{0,\ \dfrac{2gx_+-3\lambda^2}{x_+^4}\right\}, & \text{otherwise}.\end{cases}
\label{eq:Rmax}
\eeq
The second entry of $\mathcal{B}$ is the transverse eigenvalue at the horizon. $R_{\max}$ is the largest radial eigenvalue outside the horizon: the radial function $2g/x^3-3\lambda^2/x^4$ has derivative $6(2\lambda^2-gx)/x^5$, so for $0<gx_+\leq2\lambda^2$ its maximum is the peak at $r_m=2Q^2/(gM)\geq r_+$, while otherwise it decreases outwards from the horizon. A peak exists only for $g>0$: for $g\leq0$ the radial eigenvalue is negative everywhere. The positive part of the transverse eigenvalue decreases outwards, so its maximum is at $r_+$. For $\lambda=0$, $\mathcal{B}=g/4$ when $g>0$; for Schwarzschild and a neutral body, $\mathcal{B}=1/4$. For a body of given mass and radius, $b\propto M^2$, so the Hills mass scales as $M_{\rm H}\propto\mathcal{B}^{1/2}$, and
\beq
\frac{M_{\rm H}(\kappa,\epsilon)}{M_{\rm H}^{\rm neutral}}=\left[\frac{\mathcal{B}(g;\lambda)}{\mathcal{B}(1;\lambda)}\right]^{1/2},
\label{eq:hills}
\eeq
where $M_{\rm H}^{\rm neutral}$ refers to the same body without charge falling into a hole with the same $\lambda$.

At fixed $\lambda$ the exterior radial maximum $R_{\max}$ increases with $g>0$, and at $g=1$ it sets the neutral threshold $\mathcal{B}(1;\lambda)$, since the transverse eigenvalue at $r_+$ is negative for a neutral body. Requiring both entries of $\mathcal{B}$ to lie below $\mathcal{B}(1;\lambda)$ gives the exact condition, within this instantaneous model, for the Lorentz force to lower the Hills mass:
\beq
\frac{\lambda^2}{x_+}-x_+^3\,\mathcal{B}(1;\lambda)<g<1.
\label{eq:window}
\eeq
The upper bound is Eq.~\eqref{eq:helps}; the lower bound is the transverse limitation. For $\lambda=0.9$ the window is $0.216<g<1$; since infall from rest has $g\geq r_+/2M=0.718$, the upper bound alone decides. For $\lambda=0.99$ it is $0.760<g<1$. A body with $\kappa=0.5$ then has $g=0.673<1$ but $\mathcal{B}=0.125>\mathcal{B}(1;\lambda)=0.066$: with $b=0.1$ it meets the threshold outside $r_+$, while its neutral counterpart does not, although its Roche radius far from the hole would be smaller.

\begin{figure*}[t]
\centering
\includegraphics[width=\textwidth]{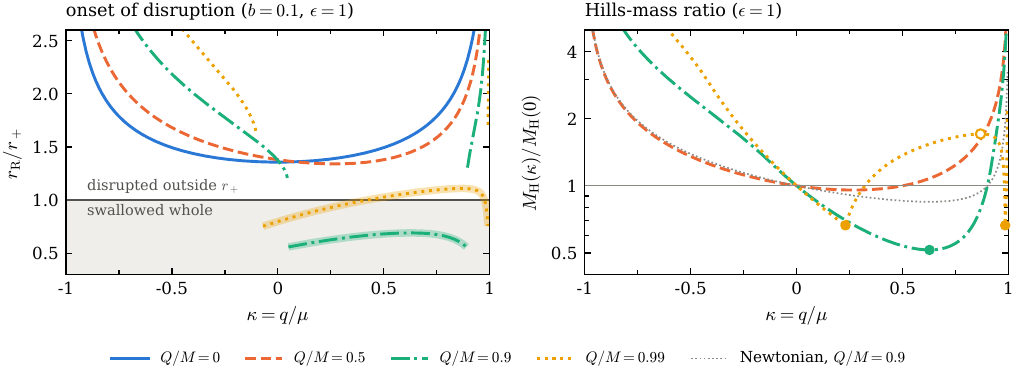}
\caption{Left: Roche radius $r_{\rm R}$ (onset of disruption) of a body with $b=0.1$ falling from rest at infinity, in units of the event-horizon radius, as a function of its charge-to-mass ratio, for several black hole charges. The criterion~\eqref{eq:roche} is followed inside the hole down to the Cauchy horizon, so a single line $r_{\rm R}=r_+$ separates bodies disrupted outside the horizon (above) from bodies swallowed whole (shaded, below). Thick translucent segments mark transverse (rather than radial) disruption. Right: Hills-mass ratio~\eqref{eq:hills} for $\epsilon=1$. The dotted grey curve is the Newtonian estimate $g^{1/2}$ for $Q=0.9M$, and the dot on the $Q=0.9M$ curve marks $\kappa_\ast=Q/r_+$, Eq.~\eqref{eq:kstar}. For $Q=0.99M$ the filled dots mark the two charges that minimize the Hills mass, $\kappa=0.230$ and $0.984$ [Eq.~\eqref{eq:gopt}], and the open circle marks $\kappa_\ast=Q/r_+$, which raises it by $71\%$.}
\label{fig:roche}
\end{figure*}

Figure~\ref{fig:roche} shows the Roche radius and the Hills-mass ratio as functions of $\kappa$ for $\epsilon=1$. For moderate black hole charges the Newtonian estimate~\eqref{eq:rR_newton} is accurate. Close to extremality, however, the horizon moves into the region where the $Q^2/r^4$ terms matter, and the gain becomes much larger. For $Q=0.9M$ the Hills mass is reduced by a factor $\simeq2$ at $\kappa\simeq\kappa_\ast$, versus $\simeq1.2$ in the Newtonian estimate. A body with $b=0.1$, which is disrupted outside the horizon when neutral, is swallowed whole for $0.05\lesssim\kappa\lesssim0.89$. Its disruption then starts only inside the hole, at $r_{\rm R}\simeq(0.55$-$0.7)\,r_+$, and in the transverse direction. The jump of $r_{\rm R}/r_+$ at $\kappa\simeq0.05$ is real: the peak of $\Tr$ drops below the binding threshold, so the outer crossing disappears and the next one is the growth of $\Tp$ below $r_+$. For $\lambda\to1$ a new limitation appears: at large $\kappa$ the transverse eigenvalue at the horizon becomes positive (pancaking), and the curve for $Q=0.99M$ rises above $r_+$ again. This is the lower bound of Eq.~\eqref{eq:window}. At $Q=0.99M$ the same body is swallowed whole again in a narrow interval, $0.976<\kappa<0.992$.

The global minimum of $\mathcal{B}$ over $g$, which may require $\epsilon>1$, lies where the exterior radial peak equals the transverse eigenvalue at the horizon. With $h=\lambda^2/x_+$ and $z=g/h$ this condition reads $z^4/16=1-z$, whose positive root is $z_0=0.94925$, so that
\beq
g_{\rm opt}=z_0\frac{\lambda^2}{x_+},\qquad \mathcal{B}(g_{\rm opt};\lambda)=(1-z_0)\frac{\lambda^2}{x_+^4}.
\label{eq:gopt}
\eeq
For infall from rest at infinity $g\geq g_{\min}=x_+/2$, so the best attainable value is $g=\max(g_{\min},g_{\rm opt})$. When $g_{\min}\geq g_{\rm opt}$, $\mathcal{B}$ increases with $g$ over the attainable range, and the minimum over $\kappa$ is attained at $\kappa_\ast=Q/r_+$. One finds
\beq
b_{\rm crit}^{\min}=\begin{cases}\dfrac{x_+^2-3\lambda^2}{x_+^4},&\lambda\leq\dfrac45,\\[3mm]
\dfrac{x_+^4}{256\lambda^6},&\dfrac45\leq\lambda\leq\lambda_t,\\[3mm]
(1-z_0)\dfrac{\lambda^2}{x_+^4},&\lambda\geq\lambda_t,\end{cases}
\label{eq:bmin}
\eeq
with $\lambda_t=0.950740$, where $g_{\min}=g_{\rm opt}$. The switch at $\lambda=4/5$ occurs when $r_m=4Q^2/r_+$ crosses the horizon. For $\lambda>\lambda_t$ the transverse stretching at the horizon takes over: the optimum is $g_{\rm opt}>g_{\min}$, and both roots of $g_{\rm opt}\kappa^2-\lambda\kappa+1-g_{\rm opt}=0$ are admissible. For $\lambda=0.99$ they are $\kappa=0.230$ and $\kappa=0.984$, both with $M_{\rm H}/M_{\rm H}^{\rm neutral}=0.665$, whereas the horizon potential $\kappa_\ast=0.868$ \emph{raises} the Hills mass by $71\%$ (Fig.~\ref{fig:roche}, right). Near extremality, reducing the radial stretching too much exposes the body to transverse stretching at the horizon.

\begin{figure}[t]
\centering
\includegraphics[width=\columnwidth]{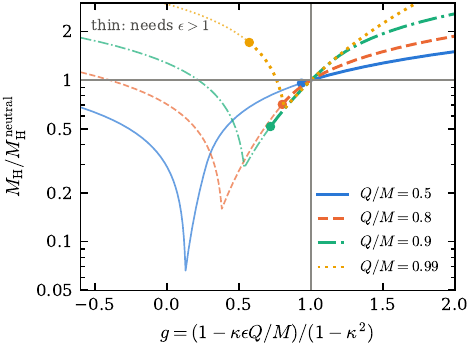}
\caption{Universal Hills-mass ratio as a function of $g$, Eq.~\eqref{eq:g}, for several black hole charges. Thick lines: values reachable by bodies falling from rest at infinity ($g\geq r_+/2M$, the dot marking $g_{\min}$). Thin lines: values that require $\epsilon>1$. The neutral body sits at $g=1$.}
\label{fig:universal}
\end{figure}

Since $b_{\rm crit}$ depends only on $g$, Fig.~\ref{fig:universal} summarizes all $(\kappa,\epsilon)$ at once. Each curve has a sharp minimum at the $g_{\rm opt}(\lambda)$ of Eq.~\eqref{eq:gopt}, where the radial and transverse limitations balance. For small $\lambda$ this minimum lies at $g\ll1$, i.e.\ near $\Meff\simeq0$. It is reachable only with $\epsilon>1$: the boost enhancement of the electric tides then nearly cancels the gravitational ones. Table~\ref{tab:hills} collects the optimal values.

\begin{table}[t]
\caption{Optimal Hills-mass reduction. Columns: black hole charge; neutral critical binding $\mathcal{B}(1;\lambda)$; best $\kappa$ and Hills-mass ratio for infall from rest at infinity ($\epsilon=1$); global optimum $g_{\rm opt}$ of Eq.~\eqref{eq:gopt}, the corresponding ratio, and the minimal energy needed to reach it. For $\lambda>\lambda_t$ two charges reach the optimum at $\epsilon=1$, and both are listed. For $g_{\rm opt}\leq1/2$, $\epsilon_{\min}=1/\lambda$ is an infimum, approached only for $\kappa\to1$; for $g_{\rm opt}>1/2$, $\epsilon_{\min}=\max\{1,2\sqrt{g_{\rm opt}(1-g_{\rm opt})}/\lambda\}$, reached at $\kappa=\sqrt{(1-g_{\rm opt})/g_{\rm opt}}$ when the second entry exceeds one.}
\label{tab:hills}
\begin{ruledtabular}
\begin{tabular}{ccccccc}
$Q/M$ & $\mathcal{B}(1;\lambda)$ & $\kappa^{(\epsilon=1)}_{\rm best}$ & $\dfrac{M_{\rm H}}{M_{\rm H}^{\rm neutral}}\Big|_{\epsilon=1}$ & $g_{\rm opt}$ & $\dfrac{M_{\rm H}}{M_{\rm H}^{\rm neutral}}\Big|_{\rm opt}$ & $\epsilon_{\min}$\\
\hline
0.5  & 0.246  & 0.268 & 0.96 & 0.127 & 0.07 & 2.00\\
0.8  & 0.195  & 0.500 & 0.71 & 0.380 & 0.16 & 1.25\\
0.9  & 0.118  & 0.627 & 0.52 & 0.535 & 0.29 & 1.11\\
0.95 & 0.085  & 0.724 & 0.43 & 0.653 & 0.43 & 1.002\\
0.99 & 0.066  & \begin{tabular}[c]{@{}c@{}}0.230\\ 0.984\end{tabular} & 0.66 & 0.815 & 0.66 & 1.00\\
\end{tabular}
\end{ruledtabular}
\end{table}

\begin{figure*}[t]
\centering
\includegraphics[width=\textwidth]{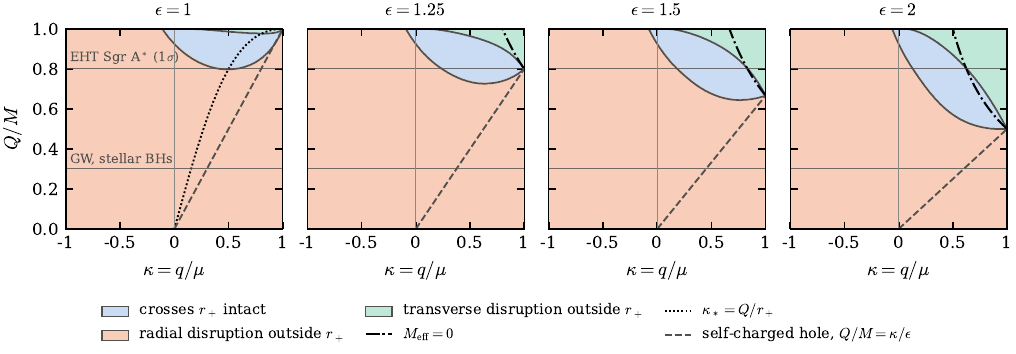}
\caption{Fate of a body with binding parameter $b=0.1$ in the plane of black hole charge $Q/M$ and body charge-to-mass ratio $\kappa=q/\mu$, for increasing energy per unit mass $\epsilon$ ($\epsilon=1$: falling from rest at infinity; $\epsilon>1$: boosted infall). Blue: the body crosses $r_+$ intact. Orange and green: the criterion~\eqref{eq:roche} is met outside $r_+$, with radial (spaghettification) or transverse (pancaking) stretching, respectively. The dash-dotted line is $\Meff=0$, i.e.\ $\kappa=M/(\epsilon Q)$; to its right the radial tide is compressive everywhere. The dotted line in the first panel is the optimal charge $\kappa_\ast=Q/r_+$, Eq.~\eqref{eq:kstar}. The dashed line, $Q/M=\kappa/\epsilon$, is the charge of a hole built by accreting the same population, Eq.~\eqref{eq:selfcharge}; such holes lie on or below it. The horizontal lines are current $1\sigma$ upper bounds on black hole charges from gravitational waves (stellar-mass holes)~\cite{Gupta2021,Bozzola2021} and from the EHT image of Sgr~A$^\ast$~\cite{Vagnozzi2023}. For a neutral body ($\kappa=0$) the threshold is $Q\simeq0.92M$ at all $\epsilon$.}
\label{fig:phasemap}
\end{figure*}

Figure~\ref{fig:phasemap} turns these results into a phase diagram in the $(\kappa,Q/M)$ plane for a fixed body ($b=0.1$). Each boundary solves $\mathcal{B}(g;\lambda)=b$, so along it $g$ varies with $\lambda$. For infall from rest ($\epsilon=1$) the intact region is a lobe at $Q\gtrsim0.8M$ and $0\lesssim\kappa\lesssim0.9$, centred on $\kappa_\ast=Q/r_+$; the lowest black hole charge that allows the body through, $Q\simeq0.80M$, is reached at $\kappa\simeq\kappa_\ast=0.5$. Negative $\kappa$ always makes disruption easier than for a neutral body, but it does not imply disruption for every body: at $Q=0.99M$ the intact interval extends from $\kappa\simeq-0.098$ to $0.418$, and a second, narrow interval, $0.976<\kappa<0.992$, is too thin to see in the figure. Boosting the infall has two effects. First, the lobe moves to smaller $\kappa$ at fixed $Q$: for $Q=0.9M$ the intact window shrinks from $0.05\lesssim\kappa\lesssim0.89$ at $\epsilon=1$ to $0.02\lesssim\kappa\lesssim0.43$ at $\epsilon=2$, because the boost-enhanced electric tide needs less charge to cancel the gravitational one. Second, the lobe extends to smaller black hole charges: the lowest $Q$ is $\simeq0.73M$, $0.65M$ and $0.50M$ for $\epsilon=1.25$, $1.5$ and $2$, reached at $\kappa\simeq0.64$, $0.77$ and $0.95$. For larger $\epsilon$ the tip approaches $Q\to M/\epsilon$ with $\kappa\to1$, where $\Meff$ and $1-\kappa^2$ vanish together, so it requires marginally bound bodies. Beyond the line $\Meff=0$ the electric repulsion over-compensates gravity and the body is pancaked (green). Boosted infall therefore helps less-charged holes, but only within a narrow, fine-tuned band of $\kappa$.

\subsection{Dynamical test: an interacting charged binary}

The criterion~\eqref{eq:roche} is instantaneous. For radial infall, a body that reaches $r_{\rm R}$ crosses the horizon within roughly one internal dynamical time, so the criterion marks the onset of disruption rather than its completion. To check that the instantaneous estimates capture the trend of the actual dynamics, we integrated Eq.~\eqref{eq:pair} for a binary of identical particles, with $b=2\mu_{\rm p}M^2/\ell_0^3$ ($\eta=1$). With $s=\sqrt{1-\kappa^2}\,\tau/M$, $\bm y=\bm\ell/\ell_0$, $x=r/M$ and primes denoting $d/ds$, Eqs.~\eqref{eq:feff} and \eqref{eq:pair} become
\beqn
\bm y''&=&{\rm diag}(R,P_\perp,P_\perp)\,\bm y-\frac{b\,\bm y}{|\bm y|^3},\nn\\
(x')^2&=&\frac{\epsilon^2-1}{1-\kappa^2}+\frac{2g}{x}-\frac{\lambda^2}{x^2},
\label{eq:binary_rescaled}
\eeqn
where $R=2g/x^3-3\lambda^2/x^4$ and $P_\perp=\lambda^2/x^4-g/x^3$ are the two entries of Eq.~\eqref{eq:criterion_g}. For $\epsilon=1$ the binary therefore depends on the charges only through $g$, like the instantaneous criterion; for boosted infall it also depends on $(\epsilon^2-1)/(1-\kappa^2)$. We start the binary on a circular relative orbit in the $(\h r,\h\theta)$ plane, $\bm y=(\cos\phi,\sin\phi)$ and $\bm y'=\sqrt b\,(-\sin\phi,\cos\phi)$, with its centre of mass at $r=400M$ falling from rest at infinity ($\epsilon=1$), and integrate with the DOP853 method~\cite{Hairer1993} as implemented in SciPy~\cite{Virtanen2020} (relative and absolute tolerances $10^{-10}$ and $10^{-12}$) until $x=x_+$. We count a phase as unbound if its internal Keplerian energy $E_{\rm K}=\tfrac12|\bm y'|^2-b/|\bm y|$ is positive at horizon crossing. For each $b$ we use 256 uniformly spaced phases on $[0,\pi)$, locate the zeros of $E_{\rm K}(\phi)$ by linear interpolation, and define $b_{50}$ as the binding at which half of the phases are unbound, found with Brent's method. Starting at $r=100M$ or $250M$ instead, or using 128 phases, changes the mass ratios quoted below by less than $1\%$.

\begin{figure*}[t]
\centering
\includegraphics[width=\textwidth]{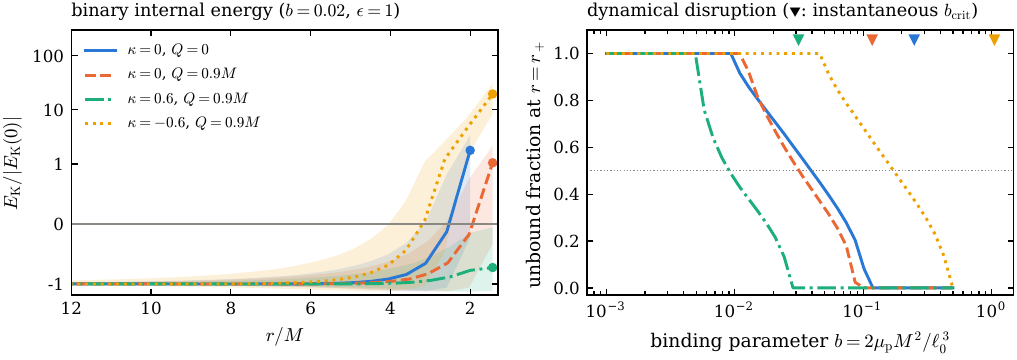}
\caption{Interacting binary of two identical particles (binding parameter $b=2\mu_{\rm p}M^2/\ell_0^3$) falling from rest at infinity, integrated from $r=400M$ with Eq.~\eqref{eq:binary_rescaled}. Left: internal Keplerian energy, in units of its initial value, for $b=0.02$: median over 64 initial phases (lines) and interquartile range (bands); dots mark the median at $r_+$. For this binding the median neutral binary, with or without black hole charge, and the binary with $\kappa=-0.6$ are unbound at $r_+$, whereas the like-charged binary with $\kappa=0.6$ is still bound. Right: fraction of 256 initial phases on $[0,\pi)$ for which the binary is unbound at $r=r_+$; the dotted line marks one half, which defines $b_{50}$. Triangles mark the instantaneous estimate $b_{\rm crit}$, Eq.~\eqref{eq:Bcrit}.}
\label{fig:pair}
\end{figure*}

Figure~\ref{fig:pair} shows the results. For $Q=0.9M$ we find $b_{50}=0.0317$, $0.00903$ and $0.173$ for $\kappa=0$, $0.6$ and $-0.6$, and $b_{50}=0.0394$ for a neutral binary falling into a Schwarzschild hole. The dynamical threshold lies a factor $3.5$-$6.4$ below the instantaneous one; since $b=\eta\,mM^2/R^3$, matching the two requires an effective $\eta_{\rm eff}=b_{\rm crit}/b_{50}\simeq3.5$-$6.4$. This reflects the short time available between $r_{\rm R}$ and $r_+$. The \emph{trend} with $\kappa$, however, is the predicted one: the dynamical Hills-mass ratios $[b_{50}(\kappa)/b_{50}(0)]^{1/2}$ are $0.53$ for $\kappa=0.6$ and $2.34$ for $\kappa=-0.6$, compared with the instantaneous estimates $0.52$ and $3.0$. A like-charged binary, despite being more loosely bound, arrives at the horizon intact more often than a neutral one. Two limitations should be kept in mind. The test covers $\epsilon=1$ only, and $E_{\rm K}(r_+)>0$ is itself an instantaneous diagnostic in a time-dependent tide. Moreover, a two-particle system cannot establish the fate of a fluid star, whose response also involves pressure and internal oscillations.

\section{Dark-sector realizations and restrictions}
\label{sec:darksector}
\emph{Which $U(1)$.} Nothing in Secs.~\ref{sec:motion}-\ref{sec:roche} depends on the $U(1)$ being electromagnetism. The analysis applies to any unbroken $U(1)$ coupled minimally to gravity, provided $Q$ and $q$ are charges under the same field. The gauge boson must be massless: static black holes cannot support an exterior massive vector field~\cite{Bekenstein1972a,Bekenstein1972b}, so a dark photon with a mass would not give an RN hole. For ordinary electromagnetism the relevant numbers are tiny. An idealized plasma estimate gives an equilibrium net charge of about $78\,$C per solar mass [Ref.~\cite{Zajacek2018}, Eq.~(19)], see Ref.~\cite{Rosseland1924} for the original stellar estimate; this corresponds to $\kappa\approx5\times10^{-19}$. The bound $Q\lesssim3\times10^8\,$C for Sgr~A$^\ast$~\cite{Zajacek2018} implies $\lambda\lesssim10^{-18}$, and astrophysical holes are efficiently discharged by pair production and plasma accretion~\cite{Gibbons1975}. For a dark $U(1)$, instead, the hole is fed by nearly collisionless dark matter at the Bondi rate, and near-extremal charges survive over cosmological times for a wide range of parameters~\cite{Cardoso2016}. In minicharged models the particles also carry a small electric charge. We assume, as in Ref.~\cite{Cardoso2016}, that the electric part is screened by ordinary plasma and only the dark charge matters.

\emph{Charge-to-mass ratio of the constituents.} A particle of mass $m$ and dark coupling $\alpha_{\rm D}$ has
\beq
\kappa_{\rm p}=\frac{\sqrt{\alpha_{\rm D}}\,M_{\rm Pl}}{m}\simeq1.2\times10^{19}\,\sqrt{\alpha_{\rm D}}\left(\frac{\rm GeV}{m}\right).
\label{eq:kappap}
\eeq
For comparison, a proton has $\kappa_{\rm p}\simeq1.1\times10^{18}$. Two regimes must be distinguished.
\begin{enumerate}
\item[(i)] If $\kappa_{\rm p}\gg1$, a self-gravitating body cannot hold a large net charge. An excess particle at its surface is expelled unless $\kappa\kappa_{\rm p}<1$, so $\kappa<1/\kappa_{\rm p}\ll1$. A body made of two opposite species is, moreover, a conductor, which violates the uniform-$\kappa$ assumption (see Sec.~\ref{sec:discussion}). This is the situation of ordinary matter.
\item[(ii)] If $\kappa_{\rm p}\lesssim1$, i.e.\
\beq
\alpha_{\rm D}\lesssim\left(\frac{m}{M_{\rm Pl}}\right)^2\simeq6.7\times10^{-39}\left(\frac{m}{\rm GeV}\right)^2,
\label{eq:alphaD}
\eeq
the dark force between constituents is at most as strong as gravity. A body made of a single, charge-asymmetric species~\cite{Kaplan2009} then has exactly $\kappa=\kappa_{\rm p}$, uniform and unscreened: this is the setup of this paper. A mixture with neutral matter has a mass-averaged charge-to-mass ratio $f\kappa_{\rm p}$, with $f$ the mass fraction of the charged species, but its constituents do not share one $\kappa$: Eqs.~\eqref{eq:pair}-\eqref{eq:roche} apply to it only if internal forces lock the two species together against the differential Lorentz force of Sec.~\ref{sec:roche}.
\end{enumerate}
Regime (ii) requires very weak couplings or very heavy particles, e.g.\ $\alpha_{\rm D}\lesssim7\times10^{-33}$ for $m=1\,$TeV. Its main phenomenological restriction is that a charged species that makes up a sizeable fraction of the dark matter feels a long-range force between dark-matter particles. This force weakens their mutual gravity by $(1-\kappa_{\rm p}^2)$ and violates the equivalence principle between dark and visible matter. Tidal streams of the Sagittarius dwarf constrain long-range dark-matter forces~\cite{Kesden2006}, but those analyses consider attractive forces, or repulsion between halos of opposite charge with attraction within each halo, not the same-sign repulsion within a single population considered here. We therefore use $\kappa\leq0.3$, a dark force about $10\%$ of gravity, only as a benchmark. The weak gravity conjecture~\cite{ArkaniHamed2007} requires, in addition, some state with $\kappa\geq1$. That state must be heavy enough that Schwinger pair production does not discharge the hole, a mild requirement for astrophysical masses~\cite{Cardoso2016}.

\emph{A no-go for self-charged holes.} Suppose the hole acquired its charge by accreting matter from the same population that later falls into it, with charge-to-mass ratio $\kappa$ and energy per unit mass $\epsilon$. Each accreted element changes the charge by $\kappa\,d\mu$ and the mass by $\epsilon\,d\mu$, so $dQ/dM=\kappa/\epsilon$ and
\beq
\lambda(M)=\frac{\kappa}{\epsilon}+\left(\lambda_0-\frac{\kappa}{\epsilon}\right)\frac{M_0}{M}\ \longrightarrow\ \frac{\kappa}{\epsilon}.
\label{eq:selfcharge}
\eeq
Equation~\eqref{eq:selfcharge} assumes a common $\kappa$ and a constant energy per unit mass $\epsilon$ deposited by the accreted matter. A hole that starts neutral therefore always has $\lambda<\kappa/\epsilon$. Then $\kappa\epsilon\lambda<\kappa^2$, and Eq.~\eqref{eq:g} gives $g>1$: the Lorentz force always makes disruption \emph{easier}. At saturation $g=1$ exactly, and the body behaves as if it were neutral. Accreting neutral matter in addition only lowers $\lambda$. In Fig.~\ref{fig:phasemap} self-charged holes lie on or below the dashed line, which enters the intact region only where a neutral body would survive anyway. This also explains the kinematic limit $\kappa\lambda<1$ for accretion from rest found in Ref.~\cite{Cardoso2016}: it is the condition $\Meff>0$. A gain therefore requires $\lambda>\kappa/\epsilon$. This needs a hole charged by a different source: a dark population with a larger $\kappa/\epsilon$ (for instance diffuse dark gas with a larger charge fraction than the clumps), a primordial charge, or clumps that fall in with a larger energy than the matter that charged the hole.

\emph{Bounds on black hole charges.} The metric tests constrain $Q^2$ for any $U(1)$. Gravitational-wave inspirals give typical bounds $|q/m|\lesssim0.2$-$0.3$ at $1\sigma$ for selected stellar-mass binaries~\cite{Gupta2021}, and a waveform-distinguishability estimate for GW150914 allows charge-to-mass ratios up to $\simeq0.3$~\cite{Bozzola2021}. The EHT image of Sgr~A$^\ast$ gives $Q\lesssim0.8M$ at $1\sigma$ and $Q\lesssim0.95M$ at $2\sigma$~\cite{Vagnozzi2023}; the image of M87$^\ast$ provides comparable constraints~\cite{Kocherlakota2021}. These results refer to different black holes and analyses and do not amount to a population-wide limit, so we use them as benchmarks. Because the gain grows quickly with $\lambda$ (Table~\ref{tab:hills}), they translate into conditional estimates for infall from rest:
\begin{itemize}
\item If $\lambda\leq0.3$, the Hills mass can be lowered by at most $1.2\%$.
\item If $\lambda\leq0.8$, it can be lowered by at most $29\%$, or $23\%$ if in addition $\kappa\leq0.3$.
\item Only near $\lambda\simeq0.95$, the $2\sigma$ limit for Sgr~A$^\ast$, do reductions by factors $\simeq2.3$ (or $\simeq1.6$ for $\kappa\leq0.3$) remain possible.
\end{itemize}
Larger gains at small $\lambda$ require boosted infall with $\epsilon\gtrsim1/\lambda$ (Table~\ref{tab:hills}). For $\lambda=0.3$ this means $\epsilon\gtrsim3$, together with $\kappa\to1$, a fine-tuned and marginally bound configuration that is in tension with the bound on $\kappa$.

\emph{Phenomenology.} In the viable window ($\lambda\gtrsim0.8$, $0<\kappa\lesssim0.3$, separately charged holes) the effect shifts the boundary between dark compact objects that are disrupted outside the horizon and those swallowed whole by tens of per cent in the Hills mass. Purely dark objects produce no electromagnetic flare, so their observables would be gravitational: the waveform of a compact object plunging intact differs from that of a tidally disrupted one. Objects that carry a visible tracer, and visible stars falling into charged holes, can instead be counted through their flares (Sec.~\ref{sec:conclusions}). A quantitative assessment requires the extended-body modelling discussed in Sec.~\ref{sec:discussion} and is left for future work.

\section{Discussion}
\label{sec:discussion}
\emph{Uniform charge-to-mass ratio.} We assumed that the charge is frozen into the matter in proportion to the mass. A conductor would instead screen the external field in its interior and carry its charge on the surface. A multi-species plasma would be polarized by the differential force $\delta\kappa\,F^\mu{}_\alpha u^\alpha$, which is of zeroth order in the separation and generically dominates over tides. The present results apply to insulating, homogeneously charged matter, e.g.\ dust grains of identical composition, or to a single charge-asymmetric dark species with $\kappa_{\rm p}\lesssim1$ [regime (ii) of Sec.~\ref{sec:darksector}].

\emph{Self-force and back-reaction.} The centre of mass accelerates relative to free fall and radiates. Radiation reaction and the electromagnetic and gravitational self-forces are suppressed by $\kappa^2 m/M$ and $m/M$ relative to the external forces~\cite{DeWitt1960,Poisson2011}, and the back-reaction of the body on the metric is likewise neglected. For $m\ll M$ both are small.

\emph{Interior of the hole.} The scan of the Roche radius in Fig.~\ref{fig:roche} continues formally inside the hole, down to the Cauchy horizon; any continuation beyond $r_-$ is itself questionable because of the instability of the Cauchy horizon~\cite{Simpson-Penrose}. Inside $r_+$ the transverse eigenvalue becomes positive, but that does not by itself imply disruption. For $\epsilon=1$, $Q\neq0$ and $g>0$, the infall ends at the bounce $x_b=\lambda^2/(2g)$, inside $r_-$, where the transverse entry of Eq.~\eqref{eq:criterion_g} reaches its largest value along the infall, $8g^4/\lambda^6$. For $\lambda=0.9$ and $\kappa=0$ this value is $15.05$, so a body with $b=20$ stays below the threshold even at the bounce.

\emph{Beyond radial infall and RN.} For non-radial orbits, or in Kerr-Newman and magnetized (Wald) backgrounds~\cite{Wald1974}, the comoving observer sees a magnetic field. The velocity-dependent term $\kappa F^\mu{}_\alpha D\xi^\alpha/d\tau$ in Eq.~\eqref{Deviation2} then no longer vanishes. It acts like a Larmor force on the relative motion and can confine transverse displacements, which is a genuinely new cohesion mechanism, absent here. The homogeneous-sphere model of Eq.~\eqref{eq:body} captures only the inward pull of the body's own field; a fluid star in equilibrium also has pressure, and its tidal response involves internal oscillations. The instantaneous criterion~\eqref{eq:roche} could therefore be refined with affine stellar models or with charged versions of Chandrasekhar's ellipsoidal figures of equilibrium~\cite{Chandrasekhar1969}, and in Fermi normal coordinates beyond linear order~\cite{ManasseMisner1963,Ishii2005}.

\section{Conclusions}
\label{sec:conclusions}
We derived the exact comoving tidal tensor for uniformly charged matter falling radially into an RN black hole. It includes the curvature term, the boost-enhanced gradient of the black hole electric field, and a Bell-type inertial stretching that comes from Fermi-Walker transport. The result maps onto the geodesic tidal tensor of a fictitious RN geometry with $\Meff=M-\kappa\epsilon Q$ and $\Qeff^2=(1-\kappa^2)Q^2$. Once self-gravity and self-repulsion are included, cohesion depends on charges and energy only through $g=(1-\kappa\epsilon Q/M)/(1-\kappa^2)$.

The answer to the question posed in the Introduction is a qualified \emph{yes}. Far from the hole, like-sign charges with $\kappa<\epsilon Q/M$ shrink the Roche radius. Close to the horizon, transverse stretching bounds the useful charges from below as well, and the Hills mass decreases exactly within the window of Eq.~\eqref{eq:window}. For infall from rest at infinity the optimal charge-to-mass ratio is the horizon potential $Q/r_+$ up to $Q/M\simeq0.951$, and the Hills mass can be halved for $Q=0.9M$; closer to extremality the optimum moves away from $Q/r_+$, and at $Q=0.99M$ that choice raises the Hills mass by $71\%$. With relativistic injection the leading tidal terms can be almost cancelled, and the Hills mass can drop by an order of magnitude. The gain is limited by the weakening of the self-binding and by the residual $Q^2/r^4$ tides, which produce transverse stretching. Opposite-sign charges always make disruption easier than for a neutral body. An interacting binary confirms these trends at $\epsilon=1$, with an effective structure factor $\eta_{\rm eff}\simeq3.5$-$6.4$.

The natural arena for these effects is a dark sector with an unbroken $U(1)$, where both black holes and dark compact objects can be strongly charged. There the analysis imposes concrete restrictions. A uniformly charged body with $\kappa=\mathcal{O}(1)$ needs constituents with a gravitational-strength dark force, Eq.~\eqref{eq:alphaD}. A hole charged by the same population that falls into it, with the same specific energy, has $g\geq1$ and never helps. Taken as benchmarks, current bounds on black hole charges ($\lambda\lesssim0.3$ for selected stellar-mass holes, $\lambda\lesssim0.8$ for Sgr~A$^\ast$ at $1\sigma$) and on long-range dark-matter forces cap the reduction of the Hills mass for infall from rest at $\simeq30\%$ ($\simeq23\%$ for $\kappa\leq0.3$). The Lorentz force can therefore keep a dark configuration cohesive down to the horizon only in a narrow window: near-extremal, separately charged holes and weakly charged clumps.

\emph{Perspective: counting flares.} The Hills mass is observable as the high-mass cutoff of the tidal-disruption rate: flares from holes above $\sim10^{7.5}$-$10^{8}M_\odot$ are strongly suppressed, as expected when stars are swallowed whole~\cite{vanVelzen2018,Yao2023}. The number of flares per black hole near that cutoff is therefore a population-level probe of charged black holes and of the charged configurations that fall into them.
\begin{itemize}
\item \emph{Visible stars in charged holes.} Ordinary stars are neutral under a dark $U(1)$ ($\kappa=0$), so only $\lambda$ enters, through $\mathcal{B}(1;\lambda)$. Within our radial-infall estimate the cutoff moves to lower masses by $[\mathcal{B}(1;\lambda)/\mathcal{B}(1;0)]^{1/2}\simeq0.88$, $0.69$ and $0.52$ for $\lambda=0.8$, $0.9$ and $0.99$. For a flare mass function $dN/d\ln M_{\rm BH}\propto M_{\rm BH}^{-1/4}$ with a sharp cutoff at the Hills mass, a cutoff lowered by a factor $u$ removes a fraction $(u^{-1/4}-1)/(10^{1/8}-1)$ of the flares from holes within half a decade below the neutral cutoff: about $9\%$, $30\%$ and $54\%$. If every hole carries the same $\lambda$, and the slope of Ref.~\cite{Yao2023}, fitted between $10^{5.3}$ and $10^{7.3}M_\odot$, holds from $10^{5.3}M_\odot$ up to a neutral cutoff at $10^8M_\odot$, this is only $1$-$5\%$ of all flares; selection effects are not included. These are radial-infall estimates, not a predicted flare rate.
\item \emph{Charged configurations with a visible tracer.} A configuration with $\kappa\neq0$ produces a flare only if it carries visible matter. Examples are mirror stars, which capture ordinary matter through kinetic mixing~\cite{Curtin2020}, or debris that radiates through its minicharge. For these the flare count is controlled by $g$: like-sign charges ($g<1$) move the cutoff further down, and opposite-sign charges move it up. For $\lambda=0.9$ and $\kappa=\kappa_\ast$ the cutoff falls to $\simeq0.35$ of its Schwarzschild value, against $0.69$ for neutral stars.
\end{itemize}
The Rubin Observatory is expected to find $3.5$-$8\times10^4$ tidal disruptions in ten years~\cite{Bricman2020}, so the shape of the cutoff in the host-mass distribution will be measured with far better statistics than today. Turning it into a bound on $\lambda$ or $g$ will require modelling parabolic rather than radial orbits, loss-cone dynamics, and the degeneracy with black hole spin, which also moves the Hills mass~\cite{Kesden2012}, and with stellar structure. We leave this to future work.

\begin{acknowledgments}
C.F.B.M., L.A.O., and V.F.C.V. acknowledge Coordenação de Aperfeiçoamento de Pessoal de Nível Superior-Brasil (CAPES)-Finance Code 001, and Conselho Nacional de Desenvolvimento Científico e Tecnológico (CNPq). J.O. is funded by Conselho Nacional de Desenvolvimento Cient\'{i}fico e Tecnol\'{o}gico (CNPq) under Grant No.~405749/2023-6 and Funda\c{c}\~{a}o de Amparo \`{a} Pesquisa do Estado de Mato Grosso (FAPEMAT) under Grant No.~010/2025.

\emph{Use of AI tools.} This work made use of the large language model Claude Opus 5.5 (Anthropic), to revise the text, verify equations and numerical integrations. The authors take full responsibility for the results here presented.
\end{acknowledgments}

\appendix
\section{Frame components}
\label{app:components}

In this Appendix, we discuss the components of the covariant derivative of the electromagnetic field tensor and the curvature tensor required in Sec.~III. It is convenient to first evaluate these quantities in the static orthonormal frame in the region $r>r_+$ and then transform to the comoving frame of the radially infalling particle. The static orthonormal basis is given by
\begin{equation*}
e_{\hat{t}}=f^{-1/2}\partial_t,
    \qquad
e_{\hat{r}}=f^{1/2}\partial_r,
\end{equation*}
\begin{equation*}
e_{\hat{\theta}}=\frac{1}{r}\partial_\theta,
    \qquad
e_{\hat{\varphi}}=\frac{1}{r\sin\theta}\partial_\varphi.
\end{equation*}
In this frame, the electromagnetic field is purely radial, with $F_{\hat{t}\hat{r}}=Q/r^2$. The independent nonvanishing components of its covariant derivative are
\begin{equation}
\begin{split}
\nabla_{\hat{r}}F_{\hat{t}\hat{r}}
    &=-\frac{2Q\sqrt{f}}{r^3},\\
\nabla_{\hat{\theta}}F_{\hat{t}\hat{\theta}}
    &=
\nabla_{\hat{\varphi}}F_{\hat{t}\hat{\varphi}}
    =\frac{\sqrt{f}}{r}F_{\hat{t}\hat{r}}
    =\frac{Q\sqrt{f}}{r^3}.
\end{split}
\end{equation}
Thus, although the electric field has only a radial component, its covariant gradient has non vanishing transverse components. The radial and transverse contributions satisfy
\begin{equation*}
    \nabla_{\hat{r}}F_{\hat{t}\hat{r}}
    +\nabla_{\hat{\theta}}F_{\hat{t}\hat{\theta}}
    +\nabla_{\hat{\varphi}}F_{\hat{t}\hat{\varphi}}
    =0,
\end{equation*}
consistently with the Maxwell equations. The comoving tetrad introduced in Eq.~(\ref{tetrad}) is related to the static tetrad by a radial Lorentz boost,
\begin{equation*}
\begin{split}
    e_{\hat{0}}&=
    \cosh\beta\,e_{\hat{t}}
    +\sinh\beta\,e_{\hat{r}},\\
    e_{\hat{1}}&=
    \sinh\beta\,e_{\hat{t}}
    +\cosh\beta\,e_{\hat{r}},
\end{split}
\end{equation*}
with
\begin{equation*}
    \cosh\beta=\frac{X}{\sqrt{f}},
    \qquad
    \sinh\beta=-\frac{P}{\sqrt{f}},
\end{equation*}
so the radial and temporal components in the comoving frame are given by
\begin{equation*}
\begin{split}
    \nabla_{\hat{1}}F_{\hat{0}\hat{1}}
    &=
    \cosh\beta\,
    \nabla_{\hat{r}}F_{\hat{t}\hat{r}}
    =-\frac{2QX}{r^3},\\
    \nabla_{\hat{0}}F_{\hat{0}\hat{1}}
    &=
    \sinh\beta\,
    \nabla_{\hat{r}}F_{\hat{t}\hat{r}}
    =\frac{2QP}{r^3}.
\end{split}
\end{equation*}
Similarly, the transverse components become
\begin{equation*}
\begin{split}
    \nabla_{\hat{2}}F_{\hat{0}\hat{2}}
    &=
    \cosh\beta\,
    \nabla_{\hat{\theta}}F_{\hat{t}\hat{\theta}}\\
    &=
    \nabla_{\hat{3}}F_{\hat{0}\hat{3}}
    =\frac{QX}{r^3}.
\end{split}
\end{equation*}
These expressions reproduce Eq.~(\ref{eq:gradFframe}). The curvature components~\eqref{eq:riemannframe} are boost invariant: the Weyl tensor is of Petrov type D with principal null directions in the $(t,r)$ plane, and the stress tensor of a radial electric field is invariant under radial boosts~\cite{Crispino2016}.


\section{The inertial term from Fermi coordinates}
\label{app:fermi}
In the proper reference frame of an observer with proper acceleration $\bm a$ and no rotation, $g_{00}=(1+\bm a\cdot\bm x)^2+\mathcal{O}(x^2)$ curvature terms~\cite{NiZimmermann1978}. A neighbouring particle at rest at $\bm x$ experiences the inertial acceleration $-\bm a(1+\bm a\cdot\bm x)$ in Fermi time $T$. Its proper time runs as $d\tau=(1+\bm a\cdot\bm x)\,dT$, so its own Lorentz acceleration $\kappa\bm E(\bm x)$ appears in Fermi time as $(1+\bm a\cdot\bm x)^2\kappa\bm E(\bm x)$. Expanding with $\kappa\bm E(0)=\bm a$ gives
\beq
\frac{d^2x^i}{dT^2}=a^i(\bm a\cdot\bm x)+\kappa\,x^j\partial_jE^i-R^{i}{}_{0j0}\,x^j,
\eeq
whose first term is the Bell term $\alpha^2\xi^{\h 1}$ of Eq.~\eqref{eq:radial_raw}.
\section{Derivation of the worldline deviation equation  with interactions [Eq. (\ref{eq:pair})]
\label{app:relative_motion}}
In this Appendix we derive the effective relative motion equation given in
Eq.~\eqref{eq:pair}. The derivation is performed in the orthonormal comoving Fermi-Walker frame
with the center of mass worldline. Spatial tetrad indices are denoted
by $\hat{i},\hat{j}=1,2,3$ and are raised and lowered with
$\delta_{\hat{i}\hat{j}}$.

We consider two constituents with masses $\mu_1$ and $\mu_2$, charges
$q_1$ and $q_2$, and relative separation

\begin{equation}
    \ell^{\hat{i}}
    \equiv x_2^{\hat{i}}-x_1^{\hat{i}},\qquad
    \ell \equiv\left(
    \delta_{\hat{i}\hat{j}}
    \ell^{\hat{i}}\ell^{\hat{j}}
    \right)^{1/2}.
\end{equation}

An important assumption of the construction is $\ell \ll r $ where $r=r(\tau)$ is the radial position of the centre of mass in the RN background. Thus, the physical separation between the constituents is much smaller than the characteristic radial scale over which the external gravitational and electromagnetic fields vary. This condition allows the external field to be expanded locally about the center of mass worldline and truncated at linear order in $\ell^{\hat{i}}$. The resulting external acceleration is therefore fully described by the tidal tensor $\mathcal{T}^{\hat{i}}{}_{\hat{j}}$.

We also assume weak interactions between the two constituents and slow relative motion, so that the mutual gravitational and electromagnetic interactions may be considered at Newtonian and Coulomb order, respectively.

Introducing the total mass $m$ and the reduced mass $\mu_{red}$ as
\begin{equation}
m=\mu_1+\mu_2,\qquad
\mu_{\rm red} = \frac{\mu_1\mu_2}{\mu_1+\mu_2},
\end{equation}
 and the center of mass condition $\mu_1x_1^{\hat{i}} + \mu_2x_2^{\hat{i}} =0$ gives
\begin{equation}
x_1^{\hat{i}} = -\frac{\mu_2}{m}\ell^{\hat{i}}, \qquad
x_2^{\hat{i}} = \frac{\mu_1}{m}\ell^{\hat{i}}.
\end{equation}
The kinetic energy is therefore
\begin{equation}
K=\frac{1}{2}\mu_{\rm red}
    \delta_{\hat{i}\hat{j}}
    \dot{\ell}^{\hat{i}}\dot{\ell}^{\hat{j}}.
\end{equation}
At linear order in $\ell/r$, the external acceleration difference is
\begin{equation}
a_{\rm ext}^{\hat{i}}=\mathcal{T}^{\hat{i}}{}_{\hat{j}}\ell^{\hat{j}}.
\end{equation}
The corresponding tidal potential is
\begin{equation}
U_{\rm tidal}=-\frac{1}{2}\mu_{\rm red}\mathcal{T}_{\hat{i}\hat{j}}\ell^{\hat{i}}\ell^{\hat{j}}.
\end{equation}
The mutual gravitational interaction is, to leading order,
\begin{equation}
U_{\rm grav}= -\frac{\mu_1\mu_2}{\ell},
\end{equation}
while the electrostatic interaction is
\begin{equation}
U_{\rm em} = \frac{q_1q_2}{\ell}.
\end{equation}
For a uniformly charged configuration we assume the same charge to mass ratio $\kappa$ for both constituents,
\begin{equation}
q_A=\kappa\mu_A,\qquad A=1,2,
\end{equation}
so that
\begin{equation}
U_{\rm int}=U_{\rm grav}+U_{\rm em}=
-\frac{\mu_1\mu_2(1-\kappa^2)}{\ell}.
\end{equation}
The effective Lagrangian for the relative motion is therefore
\begin{equation}
L=
\frac{1}{2}\mu_{\rm red}
\delta_{\hat{i}\hat{j}}
\dot{\ell}^{\hat{i}}\dot{\ell}^{\hat{j}}+
\frac{1}{2}\mu_{\rm red}
\mathcal{T}_{\hat{i}\hat{j}}
\ell^{\hat{i}}\ell^{\hat{j}} + \frac{\mu_1\mu_2(1-\kappa^2)}{\ell}.
\label{eq:effective_lagrangian}
\end{equation}
Applying the Euler-Lagrange equation,
\begin{equation}
\frac{d}{d\tau}
\left(\frac{\partial L}{\partial\dot{\ell}^{\hat{i}}}\right)-
\frac{\partial L}{\partial\ell^{\hat{i}}}=0,
\end{equation}
and using
\begin{equation}
\frac{\partial}{\partial\ell^{\hat{i}}}\left(
\frac{1}{\ell}\right)=-\frac{\ell_{\hat{i}}}{\ell^3},
\end{equation}
we obtain
\begin{equation}
\mu_{\rm red}\ddot{\ell}^{\hat{i}}=\mu_{\rm red}\mathcal{T}^{\hat{i}}{}_{\hat{j}}\ell^{\hat{j}}-\mu_1\mu_2(1-\kappa^2)\frac{\ell^{\hat{i}}}{\ell^3}.
\end{equation}
Finally, since
\begin{equation}
\frac{\mu_1\mu_2}{\mu_{\rm red}}=\mu_1+\mu_2,
\end{equation}
the worldline deviation equation becomes [Eq.(\ref{eq:pair})]
\begin{equation}
\frac{d^2\ell^{\hat{i}}}{d\tau^2}=
\mathcal{T}^{\hat{i}}{}_{\hat{j}}\ell^{\hat{j}}-(\mu_1+\mu_2)(1-\kappa^2)
\frac{\ell^{\hat{i}}}{|\boldsymbol{\ell}|^3}.
\label{eq:relative_motion_appen}
\end{equation}
Equation~\eqref{eq:relative_motion_appen} is therefore valid within a small local configuration approximation, $\ell/r\ll1$, together with weak internal gravity and slow relative motion. The first term contains the relativistic tidal response of the charged configuration to the RN background, whereas the second term represents the leading mutual binding interaction, combining Newtonian gravity and Coulomb repulsion.

\bibliography{refs}

\end{document}